\let\KernelDocumentLabel\label
\documentclass[aps,prl,reprint,twocolumn,superscriptaddress,nofootinbib,amsmath,amssymb,floatfix]{revtex4-2}
\usepackage[T1]{fontenc}
\usepackage{graphicx,bm,booktabs,xcolor,microtype}
\let\label\KernelDocumentLabel
\makeatletter\let\ltx@label\label\makeatother
\usepackage[colorlinks=true,linkcolor=blue!55!black,citecolor=blue!55!black,urlcolor=blue!55!black]{hyperref}

\newcommand{\Frontier}{{\upshape\textsc{Frontier}}}
\newcommand{\F}{\mathbb{F}_2}
\newcommand{\algkw}[1]{\textbf{#1}}
\newcommand{\algfn}[1]{\textsc{#1}}
\newcommand{\algcm}[1]{\;\textcolor{black!55}{\emph{// #1}}}
\newcounter{alg}
\renewcommand{\thealg}{\arabic{alg}}
\graphicspath{{figures/}}

\renewcommand{\topfraction}{0.95}
\renewcommand{\bottomfraction}{0.90}
\renewcommand{\textfraction}{0.04}
\renewcommand{\floatpagefraction}{0.88}
\renewcommand{\dbltopfraction}{0.95}
\renewcommand{\dblfloatpagefraction}{0.88}
\begin{document}

\title{Guided Frontier: Using BP to Guide Dynamic-Programming Decoding of Quantum LDPC Codes}

\author{Anthony Leverrier}
\affiliation{Inria Paris, France}

\date{9 December 2026}

\begin{abstract}
The \Frontier{} decoder approximates logical-class probabilities in quantum low-density parity-check (qLDPC) memories by sweeping across fault locations, merging partial error patterns with the same unsatisfied checks and logical action, and summing their probabilities. A central open question left by \Frontier{} is how to score partial states during this sweep so that limited memory retains those most likely to complete into valid, probable error patterns. Here we introduce \emph{Guided \Frontier{}}, which runs belief propagation (BP) to estimate how likely the remaining faults are to satisfy small blocks of checks and uses this score to guide state pruning. Across Gross $[[144,12,12]]$, BB288 $[[288,12,18]]$, and the high-rate Mitten $[[300,60,14]]$ code, a single fixed configuration outperforms published high-budget settings of leading iterative decoders, PriorTilt and Relay-BP, achieving lower logical error rates at comparable or lower single-core CPU time. Together, these results show that Guided \Frontier{} is an out-of-the-box CPU decoder well suited to high-rate qLDPC memories.
\end{abstract}

\maketitle

High-rate quantum low-density parity-check (qLDPC) codes---such as bivariate-bicycle~\cite{bravyi}, generalized-bicycle~\cite{walkingcat}, Mitten and related rate-$1/5$ non-abelian codes~\cite{mitten,hong2026}, and recent ultra-high-rate constructions~\cite{kasai2026,zhao2026quera,lee2026ultrahigh}---can encode dozens to hundreds of logical qubits per block, but decoding them under circuit-level noise is challenging because the resulting check matrices are large and full of short cycles. Plain belief propagation (BP) therefore struggles and exhibits high error floors, forcing practical decoders to add post-processing or a stronger second stage. Standard post-processing relies on ordered-statistics decoding~\cite{panteleev,roffe}---whose matrix elimination becomes expensive at scale, motivating localized variants~\cite{lsd}---and more recent alternatives include Relay-BP~\cite{relay}, PriorTilt~\cite{priortilt}, graph rewiring~\cite{gari,garipp}, search-based decoders~\cite{dtd,bpbeam,tesseract,bptesseract,jobs}, consensus matching~\cite{lee2026consensus}, and stochastic decoding~\cite{cai2026stochastic}. Even so, short cycles can still prevent iterative solvers from converging, and these methods aim for a single most likely error pattern rather than taking advantage of error degeneracy. Ideally, a decoder should instead identify the most likely logical class (coset) by summing the probabilities of all equivalent errors, as targeted by tensor-network decoders~\cite{bsv,blockbp,xu2026peps}.

Dynamic programming avoids iterative trapping sets and naturally accounts for error degeneracy by sweeping across fault locations, merging partial error patterns that share the same unsatisfied checks and logical action, and summing their probabilities into logical-class weights. For circuit-level qLDPC codes, HAMLD~\cite{hamld} truncates merged states by their prefix probability alone, whereas \Frontier{}~\cite{frontier} orders fault locations to keep the number of active checks small and separates each state's accumulated probability from a pruning score, as in classical trellis lookahead~\cite{flmbcjr}. In Ref.~\cite{frontier}, however, that score is computed from static priors, primarily one check at a time, leaving open how to prioritize partial states under tight memory budgets without discarding the completions that dominate each logical class. In addition, decoding the $X$ and $Z$ sectors of a CSS code independently ignores Pauli-$Y$ correlations between them.

\begin{figure*}[t]
\centering
\includegraphics[width=\textwidth]{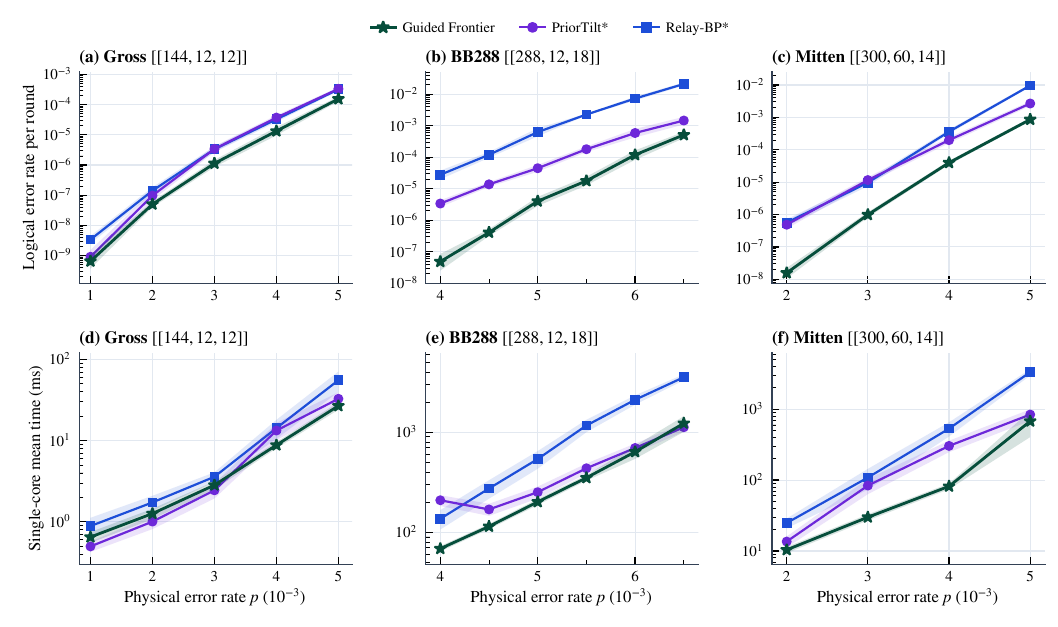}
\caption{\label{fig:perf}Performance of Guided \Frontier{} without per-code tuning across high-rate CSS qLDPC memories. \textbf{(a--c)}~Per-round block logical error rate $1-(1-P)^{1/d}$ versus physical error rate $p$ over $d$ syndrome rounds on Gross $[[144,12,12]]$, BB288 $[[288,12,18]]$, and Mitten $[[300,60,14]]$, comparing Guided \Frontier{} against enhanced versions of PriorTilt (\texttt{PriorTilt*}~\cite{priortilt}) and Relay-BP (\texttt{Relay-BP*}~\cite{relay}) equipped with the same Stage-1 BP gate and two-way $X/Z$ conditioning (asterisks mark these correlated baselines; standard single-sector baselines appear in Fig.~\ref{fig:s6_stock}). \textbf{(d--f)}~Single-core laptop CPU (Apple M4 Pro) mean decode time versus $p$ across the same three codes. Shaded bands show $95\%$ confidence intervals.}
\end{figure*}

Prior work has introduced each core ingredient separately: decision-tree~\cite{dtd}, BP-guided beam-search~\cite{bpbeam}, BP-informed Tesseract~\cite{bptesseract}, and TCBP-JOBS~\cite{jobs} decoders all use BP to score partial search states while keeping physical fault costs, block BP captures local correlations~\cite{blockbp}, and cross-sector conditioning transfers information between CSS sectors~\cite{delfossetillich,higgottbelief,liftedsurgery,bsd}. Here we introduce \emph{Guided \Frontier{}}, which brings these ideas into \Frontier{}'s dynamic programming. After an exchange between the $X$ and $Z$ sectors updates fault probabilities for Pauli-$Y$ correlations, BP estimates how likely remaining faults are to satisfy small blocks of checks. These estimates guide only which merged states survive pruning, while retained error patterns keep their exact probabilities in each logical-class sum. Paired with a fast BP gate for easy shots, a single fixed configuration outperforms high-budget PriorTilt and Relay-BP baselines across high-rate qLDPC memories (Fig.~\ref{fig:perf}).

\textit{Guided \Frontier{}.}---Consider decoding one CSS sector $A \in \{X,Z\}$, with check matrix $D_A \in \F^{m_A \times n_A}$, logical matrix $L_A \in \F^{k \times n_A}$, and syndrome $s_A \in \F^{m_A}$, together with the complementary sector $(D_B, s_B)$. Our goal is to identify the most probable logical class $\ell \in \F^k$ by summing the probabilities of all fault patterns $e \in \F^{n_A}$ satisfying $D_A e = s_A$ and $L_A e = \ell$, conditioned on $s_B$. Every shot enters a deterministic two-stage pipeline (pseudocode and implementation details appear in~\cite{supplement}):

\textit{Stage~1: Fast gated BP.}---At low noise (for example, $p \lesssim 10^{-3}$), most syndromes come from isolated faults, so trying BP with a small iteration cap first cuts average decode time substantially. Normalized min-sum BP runs first on the complementary sector $D_B$ to transfer soft information to $D_A$, and then on $D_A$. Because plain BP can occasionally converge to an error pattern in the wrong logical class, Stage~1 accepts a converged solution---and stops immediately---only when every fault's posterior log-likelihood ratio has magnitude exceeding a fixed threshold~\cite{supplement}. Remaining shots pass to Stage~2.

\textit{Stage~2: Guided \Frontier{}.}---Shots not accepted by Stage~1 enter three steps:

\emph{(i) Cross-sector conditioning.}---Pauli-$Y$ correlations between the $X$ and $Z$ sectors can be exploited by using one sector to reweight fault probabilities in the other~\cite{delfossetillich,higgottbelief,liftedsurgery,bsd}, with Ref.~\cite{bsd} adding a conditional second pass. Here we run a two-way BP exchange ($A \to B \to A$) that returns only extrinsic information from $B$---damped if $B$ does not converge---to approximate the $s_B$-conditioned fault distribution by independent probabilities $p'_j$~\cite{supplement}. Whenever $p'_j > 1/2$, we flip fault $j$---shifting $s_A$ to $\tilde{s}_A$, recording the matching logical flip, and setting $\tilde{p}_j = 1 - p'_j$ (otherwise $\tilde{p}_j = p'_j$)---so that every $\tilde{p}_j \le 1/2$. The dynamic-programming sweep then takes $(\tilde{p}, \tilde{s}_A)$ as fixed input.

\emph{(ii) Guided state scoring and coset dynamic programming.}---Given $(\tilde{p}, \tilde{s}_A)$, optimal coset decoding selects $\arg\max_{\ell \in \F^k} Z_\ell(\tilde{s}_A; \tilde{p})$, where
\begin{equation}\label{eq:coset}
Z_\ell(\tilde{s}_A;\tilde{p}) = \sum_{\substack{D_A e = \tilde{s}_A \\ L_A e = \ell}} \prod_{j=1}^{n_A} \tilde{p}_j^{e_j}(1-\tilde{p}_j)^{1-e_j}.
\end{equation}
Sweeping across columns $t=1,\dots,n_A$, checks that involve both processed ($j \le t$) and unseen ($j > t$) faults remain \emph{open} ($O_t$), and close once their last fault is processed. Partial fault patterns $e_{\le t}$ matching $\tilde{s}_A$ on closed checks and sharing the same residual syndrome $r \in \F^{|O_t|}$ on open checks and logical parity $\ell \in \F^k$ merge into one state of prefix mass
\begin{equation}\label{eq:mass}
M_t(r,\ell) = \sum_{e_{\le t}\,\mapsto\,(r,\ell)} \prod_{j \le t} \tilde{p}_j^{e_j}(1-\tilde{p}_j)^{1-e_j}.
\end{equation}
Without pruning, $M_{n_A}(0,\ell)$ equals $Z_\ell(\tilde{s}_A;\tilde{p})$; with pruning, it sums the exact $\tilde{p}$-probabilities of all retained fault patterns.

A central challenge is finding a pruning rule that approximates $Z_\ell(\tilde{s}_A;\tilde{p})$ accurately while keeping only a small number of states at each step, so that decoding complexity remains practical. Similarly to the original \Frontier{} decoder~\cite{frontier}, because a probable prefix can still leave an improbable suffix, we rank states with a suffix lookahead. The key addition in Guided \Frontier{} is computing this lookahead over small groups of checks using ordinary binary BP rather than static priors on single checks or pairs. Offline, the checks of $D_A$ are partitioned into disjoint blocks $b \in \mathcal{B}$ of up to four strongly overlapping checks. Online, whereas $\tilde{p}$ carries cross-sector priors conditioned on $s_B$, we run damped binary BP on $(D_A, \tilde{p}, \tilde{s}_A)$ to infer which faults are likely given $\tilde{s}_A$. For each block $b$ and fault $j$ participating in $b$, this pass yields a guide probability $q_{j,b}$ using only messages from checks outside $b$ (see~\cite{supplement} for details). Clipping $q_{j,b} \in [\tilde{p}_j, 1-\tilde{p}_j]$ ensures that no single open check's flip estimate is suppressed below its $\tilde{p}$-prior~\cite{supplement}. Immediately before the sweep on that shot, a backward pass over the columns computes, for each block $b$ and step $t$, the probability $P_{t,b}(u_b; q)$ that unseen faults ($j > t$) match the remaining required parity $u_b$ on the checks of $b$ ($r_a$ on open checks, $\tilde{s}_a$ on unopened checks, and $0$ on closed checks) under independent flips $q_{j,b}$. This defines the pruning score
\begin{equation}\label{eq:priority}
\sigma_t(r,\ell) = \log M_t(r,\ell) + \sum_{b \in \mathcal{B}} \log P_{t,b}(u_b; q).
\end{equation}
States more than $\Delta$ below the largest score or beyond width cap $K$ are pruned, while surviving transitions update $M_t$ strictly with $\tilde{p}_j$ and $1-\tilde{p}_j$---never with $q_{j,b}$. Compared with the original \Frontier{} decoder~\cite{frontier}, the pruning heuristic in Eq.~\eqref{eq:priority} has the same form, except that $M_t$ now incorporates cross-sector $X/Z$ correlations through $\tilde{p}$ and $P_{t,b}$ is informed by binary BP over small groups of checks.

\emph{(iii) Bidirectional sweeps.}---Using the same forward and reverse deadline column orderings as the original \Frontier{} decoder~\cite{frontier}, Stage~2 runs one forward and one reverse guided sweep at a fixed budget $(\Delta, K)$ and keeps the larger accumulated probability per logical class across the two sweeps. Only when neither sweep finds a valid completion does the decoder widen $(\Delta, K)$ and retry, falling back once to unconditioned priors if still unresolved~\cite{supplement}. It then returns the logical class with the largest accumulated probability, or declares non-convergence if no valid completion is found.

\begin{figure*}[t]
\centering
\includegraphics[width=\textwidth]{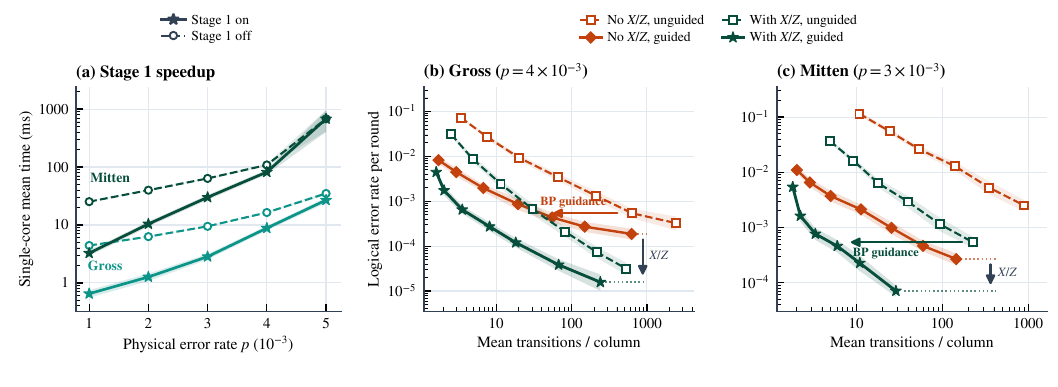}
\caption{\label{fig:guide}Dissecting Stage-1 gating, BP guidance, and $X/Z$ correlations inside \Frontier{}. \textbf{(a)}~Single-core laptop CPU (Apple M4 Pro) mean decode time with Stage~1 enabled versus disabled on Gross $[[144,12,12]]$ and Mitten $[[300,60,14]]$. \textbf{(b)}~Single forward sweeps (per-round block logical error rate versus mean evaluated transitions per column) across pruning windows $\Delta$ on Gross $[[144,12,12]]$ at $p=4\times 10^{-3}$: BP guidance compresses search work horizontally at fixed logical error rate, while $X/Z$ correlations shift the reachable error rate downward by roughly an order of magnitude. \textbf{(c)}~Same single-sweep comparison on Mitten $[[300,60,14]]$ at $p=3\times 10^{-3}$. Shaded bands show $95\%$ confidence intervals.}
\end{figure*}

\textit{Performance across high-rate qLDPC memories.}---For each $[[n,k,d]]$ code, we run equal numbers of $X$- and $Z$-basis memory experiments over $d$ syndrome rounds, counting a shot as failed whenever any logical observable is wrong or the decoder fails to converge. Throughout, we report the per-round block \emph{logical error rate}, computed from the average $d$-round failure probability $P$ as $1 - (1 - P)^{1/d}$. For a fair comparison, we evaluate enhanced versions (\texttt{PriorTilt*} and \texttt{Relay-BP*}) equipped with the same Stage-1 BP gate and two-way $X/Z$ conditioning as Guided \Frontier{}~\cite{supplement}. This makes a large difference: two-way conditioning alone lowers both baselines' error rates by roughly an order of magnitude, so comparing against standard single-sector implementations would show a dramatically larger gap in favor of Guided \Frontier{} (Fig.~\ref{fig:s6_stock}).

Figure~\ref{fig:perf} evaluates Guided \Frontier{}---without tuning parameters for each code---on Gross $[[144,12,12]]$, BB288 $[[288,12,18]]$, and Mitten $[[300,60,14]]$. Guided \Frontier{} records zero non-convergences on Gross (Fig.~\ref{fig:s1_anatomy}a) and achieves lower logical error rates than \texttt{Relay-BP*} everywhere and than \texttt{PriorTilt*} across nearly the entire tested range, with the gap widening sharply on the larger BB288 and Mitten codes (Fig.~\ref{fig:perf}a--c). Even though dynamic programming tackles a richer coset-summation problem rather than purely iterative message passing, its single-core CPU runtime remains competitive with---and on BB288 and Mitten typically faster than---both baselines (Fig.~\ref{fig:perf}d--f; tail latencies appear in Fig.~\ref{fig:s1_tails}).

On BB288 (code distance $18$, circuit-level distance $16$~\cite{cheng2026cert}; Fig.~\ref{fig:perf}b,e), the failure mechanism behind this gap is stark: every \texttt{PriorTilt*} and \texttt{Relay-BP*} failure across our sweep is a non-convergence, even with generous retry budgets (Fig.~\ref{fig:s1_anatomy}b). Guided \Frontier{} resolves nearly all of these non-convergences, cutting the logical error rate by more than an order of magnitude below \texttt{PriorTilt*} and over two orders of magnitude below \texttt{Relay-BP*} at $p=4\times 10^{-3}$---even though all three decoders receive identical conditioned inputs, confirming that guided dynamic programming drives the gain.

On the rate-$1/5$, weight-$9$ Mitten $[[300,60,14]]$ code (Fig.~\ref{fig:perf}c,f), the same failure mode dominates: nearly every \texttt{PriorTilt*} and \texttt{Relay-BP*} failure is a non-convergence (Fig.~\ref{fig:s1_anatomy}c). Guided \Frontier{} cuts the logical error rate by more than an order of magnitude below both baselines at $p=2\times 10^{-3}$ while matching or running faster than both in single-core time across the sweep. In paired comparisons against the CPU stage of the telescoping decoder developed for the Mitten study~\cite{mitten} (Fig.~\ref{fig:s2_ext}c,d), Guided \Frontier{} runs much faster on CPU, matching its logical error rate at $p=5\times 10^{-3}$ while trailing slightly in accuracy at $p=4\times 10^{-3}$. Because Mitten's denser check structure produces wider active frontiers, some hard shots still fail to converge under our default search budget, leaving headroom when more memory and compute are available.

As a blind external transfer test on pair-partition $[[196,28,10]]$ circuits~\cite{okada2026}, unmodified Guided \Frontier{} reduces failures severalfold below matched \texttt{PriorTilt*} and \texttt{Relay-BP*} at $p=3$--$4\times 10^{-3}$ with zero non-convergences and competitive CPU runtime (Fig.~\ref{fig:s5_cpm}). Across six additional paired CSS benchmarks spanning further code families and noise models (generalized-bicycle, hypergraph-product, lifted-product, SI1000, and $Y$-biased noise), Guided \Frontier{} matches or improves upon \texttt{PriorTilt*} and \texttt{Relay-BP*} overall (Fig.~\ref{fig:s4_controls}), and transfers with zero non-convergences across ten further archived \Frontier{}-only settings (including $Z$-biased noise and Mitten $[[540,108,18]]$~\cite{supplement}). Additional comparisons against published BSD+Relay~\cite{bsd} (Fig.~\ref{fig:s1_anatomy}d), BP-guided beam search~\cite{bpbeam} and BP-informed Tesseract~\cite{tesseract,bptesseract} (Fig.~\ref{fig:s2_ext}a,b), BB288-tuned \texttt{PriorTilt*} (Fig.~\ref{fig:s2_ext}e,f), and standard single-sector baselines (Fig.~\ref{fig:s6_stock}) appear in the Supplemental Material~\cite{supplement}. Guided \Frontier{} also reaches lower logical error rates than those reported for the neural decoder Cascade~\cite{gu2026cascade} on bivariate-bicycle benchmarks without any training; on Gross at $p=2\times 10^{-3}$, one M4 Pro CPU core comes within a factor of eight of Cascade's batched H200 GPU throughput ($105$ versus $14\,\mu\text{s}$ per syndrome round).

\textit{What BP guidance and $X/Z$ correlations each contribute.}---Figure~\ref{fig:guide} isolates Stage~1, BP guidance, and $X/Z$ correlations. At low noise, Stage~1 cuts single-core runtime severalfold on both Gross and Mitten (Fig.~\ref{fig:guide}a) while introducing zero wrong fast-path exits across our BB288 and Mitten sweeps and only rare ones on Gross (most of which also fail without Stage~1~\cite{supplement}). Plotting single-sweep logical error rate against mean evaluated transitions per column on Gross at $p=4\times 10^{-3}$ (Fig.~\ref{fig:guide}b) and Mitten at $p=3\times 10^{-3}$ (Fig.~\ref{fig:guide}c) separates the two Stage-2 mechanisms cleanly: BP guidance cuts search work severalfold at fixed logical error rate on identical priors, whereas $X/Z$ correlations lower the reachable logical error rate by roughly a factor of four on Mitten and an order of magnitude on Gross. Remarkably, guided sweeps reach low logical error rates with modest search budgets---retaining only tens of states per column on average on Gross and Mitten in our single-sweep ablations~\cite{supplement}---directly answering the open question of Ref.~\cite{frontier} on whether a better pruning score can compress the frontier without degrading accuracy.

\textit{Discussion and outlook.}---Several limitations and natural extensions follow from these results. Because dynamic programming tracks open checks explicitly, codes with denser check overlap can require wider frontiers, and rare widened retries on difficult shots can still produce slow single-shot tails; extending Guided \Frontier{} to bounded-latency sliding-window decoding is therefore a key step toward real-time fault-tolerant operation. Equally, our benchmarks use the simple deadline column ordering of Ref.~\cite{frontier} on a single CPU core, leaving clear headroom from improved column orderings, parallel or hardware-accelerated sweeps, and extensions to non-CSS or ultra-high-rate constructions~\cite{kasai2026,zhao2026quera,lee2026ultrahigh}.

In summary, Guided \Frontier{} combines BP-informed lookahead over small groups of checks, two-way $X/Z$ conditioning, and a gated BP first stage inside \Frontier{}'s dynamic programming. Across high-rate CSS qLDPC memories, it resolves most non-convergent failures that limit iterative decoders, achieving lower logical error rates than high-budget PriorTilt and Relay-BP baselines at competitive or lower single-core CPU runtime.

\textit{Acknowledgments.}---This work was supported by the Plan France 2030 through the project NISQ2LSQ (ANR-22-PETQ-0006).

\textit{Code and data availability.}---The C++17 and Python implementation (\href{https://gitlab.inria.fr/leverrie/guided-frontier/-/tags/v1.0.0}{\texttt{v1.0.0}}, AGPL-3.0-only) is available at \href{https://gitlab.inria.fr/leverrie/guided-frontier}{\nolinkurl{gitlab.inria.fr/leverrie/guided-frontier}}, and the benchmark datasets, circuits, tables, and plotting scripts are archived at \href{https://gitlab.inria.fr/leverrie/guided-frontier-repro}{\nolinkurl{gitlab.inria.fr/leverrie/guided-frontier-repro}} alongside the Supplemental Material~\cite{supplement}. External benchmark circuits come from the repositories of Refs.~\cite{relay,bsd,mitten} and the Unitary Foundation \href{https://github.com/unitaryfoundation/qldpc-challenge}{qLDPC challenge}.

\textit{AI use disclosure.}---AI systems---primarily OpenAI's GPT-6 Astra and Google's Gemini 4 Neon and Carbon, as well as Anthropic's Claude Opus 5.5---were used extensively throughout this project. Under the author's direction, these systems proposed most of the algorithmic improvements over the baseline \Frontier{} decoder, wrote all new decoder, benchmarking, verification, and plotting code, ran independent code and reproducibility audits, and assisted in drafting and editing the manuscript. The author directed the research program, reviewed all results and text, and takes full responsibility for the paper and released artifacts.

\clearpage
\onecolumngrid
\begin{center}
\textbf{\large Supplemental Material for \emph{Guided Frontier: Using BP to Guide Dynamic-Programming Decoding of Quantum LDPC Codes}}\\[5pt]
Anthony Leverrier\\
\emph{\small Inria Paris, France}
\end{center}
\vspace{4pt}
\twocolumngrid
\setcounter{section}{0}
\setcounter{equation}{0}
\setcounter{figure}{0}
\setcounter{table}{0}
\setcounter{secnumdepth}{2}
\renewcommand{\thesection}{\Roman{section}}
\renewcommand{\theequation}{S\arabic{equation}}
\renewcommand{\thefigure}{S\arabic{figure}}
\renewcommand{\thetable}{S\arabic{table}}
\makeatletter
\renewcommand{\theHsection}{S.\arabic{section}}
\renewcommand{\theHequation}{S.\arabic{equation}}
\renewcommand{\theHfigure}{S.\arabic{figure}}
\renewcommand{\theHtable}{S.\arabic{table}}
\makeatother
\renewcommand{\topfraction}{0.96}
\renewcommand{\bottomfraction}{0.92}
\renewcommand{\textfraction}{0.03}
\renewcommand{\floatpagefraction}{0.72}
\renewcommand{\dbltopfraction}{0.96}
\renewcommand{\dblfloatpagefraction}{0.72}
\setlength{\textfloatsep}{4pt plus 1pt minus 1pt}
\setlength{\dbltextfloatsep}{3.5pt plus 1pt minus 1pt}
\setlength{\dblfloatsep}{4.5pt plus 1pt minus 1pt}
\setlength{\floatsep}{4pt plus 1pt minus 1pt}
\setlength{\intextsep}{4pt plus 1pt minus 1pt}
\setlength{\abovecaptionskip}{2pt}
\setlength{\belowcaptionskip}{1pt}
\providecommand{\MainFigPerf}{Fig.~\ref{fig:perf}}
\providecommand{\MainFigGuide}{Figure~\ref{fig:guide}}

This Supplemental Material details the Guided \Frontier{} algorithm, pseudocode, and short derivations (Sec.~\ref{sec:alg}); the evaluation protocol, external baselines, and reproducibility archive (Sec.~\ref{sec:proto}); failure-mode anatomy, single-core tail latencies, and additional CPU comparator studies (Sec.~\ref{sec:primary}); and lookahead ablations, out-of-the-box generality, blind third-family transfer, standard single-sector baseline controls, and negative controls (Sec.~\ref{sec:controls}).

\section{Algorithm, Pseudocode, and Short Derivations}\label{sec:alg}

Guided \Frontier{} is a deterministic two-stage decoder using one fixed configuration across all CSS codes and circuit noise models. Offline compilation splits the detector error model (DEM) into the target sector $(D_A, L_A, p_A)$ and the complementary (helper) sector $(D_B, p_B)$ linked by shared Pauli-$Y$ fault mechanisms, builds forward and reverse low-cutwidth column orderings on $D_A$ using the deadline heuristic of Ref.~\cite{frontier}, and partitions target checks into disjoint probability-weighted blocks $b \in \mathcal{B}$ of size $|b| \le 4$.

Online decoding proceeds in two stages with fixed budgets:
\begin{itemize}\setlength{\itemsep}{0.4pt}\setlength{\parsep}{0pt}\setlength{\topsep}{2pt}\setlength{\leftmargin}{1.2em}
\item \emph{Stage~1 (fast gated BP):} normalized min-sum BP runs on the helper sector $D_B$ and then on $D_A$ (up to $28$ helper and $20$ target iterations). A converged solution is accepted---stopping decoding immediately---only when every fault's posterior log-likelihood ratio has magnitude at least $1.5$.
\item \emph{Stage~2(i) (cross-sector conditioning):} for shots passed to Stage~2, a two-way sum-product (SP) exchange ($A \to B \to A$, up to $20$ iterations per sector) maps helper beliefs into factorized target priors $p'_A$ via Eq.~\eqref{eq:bayes}. Any fault with $p'_{A,j} > \frac{1}{2}$ is flipped, shifting the syndrome to $\tilde{s}_A$ and recording the matching logical offset $o$ so that every $\tilde{p}_j \le \frac{1}{2}$.
\item \emph{Stage~2(ii) (block lookahead, Algorithm~\ref{alg:lookahead}):} damped binary SP on $(D_A, \tilde{p}, \tilde{s}_A)$ (up to $24$ iterations, message damping $\rho=0.85$) forms extrinsic per-block probabilities $q_{j,b} \in [\tilde{p}_j, 1-\tilde{p}_j]$ (weight $\beta=0.75$) and backward-convolves the suffix parity tables $P_{t,b}$ (at most $2^4=16$ entries per block).
\item \emph{Stage~2(iii) (bidirectional probability-mass sweep, Algorithm~\ref{alg:sweep}):} forward and reverse sweeps at width cap $K=8{,}192$ and pruning window $\Delta_1=13.0$ are merged via $\hat{Z}_\ell = \max(\hat{Z}_\ell^{\mathrm{fwd}}, \hat{Z}_\ell^{\mathrm{rev}})$. Only if both sweeps fail to converge does the decoder widen once to $\Delta_2=22.0$ (doubling $K$ if the width cap was hit) and, if still empty, retry once on the unconditioned priors $(p_A, s_A)$ before declaring non-convergence; otherwise it returns $(\arg\max_\ell \hat{Z}_\ell) \oplus o$.
\end{itemize}
These default parameters work well across all codes tested here without retuning, though $(K, \Delta_1, \Delta_2)$ and the BP iteration limits can be optimized for a specific code and noise model. Minor numerical guardrails (LLR clipping, stall limits, and nonconvergence checks) are frozen in the public codebase and documented in \href{https://gitlab.inria.fr/leverrie/guided-frontier-repro}{\texttt{guided-frontier-repro}}.

\begin{figure*}[t]
\centering
\scriptsize
\begin{minipage}[t]{0.49\textwidth}
\raggedright
\refstepcounter{alg}\label{alg:lookahead}%
\rule{\linewidth}{0.8pt}\vspace{1.5pt}
\noindent\textbf{Algorithm~\thealg\ (Stage~2(ii)):} \algfn{BlockLookahead}$(D_A, \tilde{p}, \tilde{s}_A, \mathcal{B})$\\[-2pt]
\rule{\linewidth}{0.4pt}\vspace{1pt}
\begin{enumerate}\setlength{\itemsep}{0.95pt}\setlength{\parsep}{0pt}\setlength{\leftmargin}{1.35em}
\item Run damped binary SP on $(D_A, \tilde{p}, \tilde{s}_A)$ ($\le 24$ iter., $\rho{=}0.85$) $\to$ check-to-variable LLRs $m_{a \to j}$
\item \algkw{for each} block $b \in \mathcal{B}$ \algkw{and} fault $j$ touching $b$ \algkw{do}
\item \quad $\lambda^{\mathrm{ext}}_{j \to b} \leftarrow \sum_{a \in N(j) \setminus b} m_{a \to j}$ \algcm{exclude checks inside $b$}
\item \quad $q_{j,b} \leftarrow \mathrm{clip}\!\bigl((1{+}\exp(\tilde{L}_{0,j}{+}\beta\lambda^{\mathrm{ext}}_{j \to b}))^{-1},\,\tilde{p}_j,\,1{-}\tilde{p}_j\bigr)$ \algcm{$\beta{=}0.75$}
\item \algkw{for each} block $b \in \mathcal{B}$ \algkw{do} \algcm{backward suffix convolution}
\item \quad $P_{n_A,b}(u) \leftarrow \mathbf{1}[u = 0]$ \quad $\forall\, u \in \F^{|b|}$
\item \quad \algkw{for} $t = n_A, n_A{-}1, \dots, 1$ \algkw{do}
\item \quad\quad \algkw{if} col.\ $t$ touches $b$ with incidence vector $\mu_{t,b}\in\F^{|b|}$ \algkw{then}
\item \quad\quad\quad $P_{t-1,b}(u) \leftarrow (1{-}q_{t,b})\,P_{t,b}(u) + q_{t,b}\,P_{t,b}(u \oplus \mu_{t,b})$ $\;\forall\,u$
\item \quad\quad \algkw{else} $P_{t-1,b} \leftarrow P_{t,b}$
\item \algkw{return} $\{P_{t,b}\}$ \algcm{prob.\ that faults $j>t$ yield parity $u$ on $b$}
\end{enumerate}
\vspace{1pt}\rule{\linewidth}{0.8pt}
\end{minipage}\hfill
\begin{minipage}[t]{0.485\textwidth}
\raggedright
\refstepcounter{alg}\label{alg:sweep}%
\rule{\linewidth}{0.8pt}\vspace{1.5pt}
\noindent\textbf{Algorithm~\thealg\ (Stage~2(iii)):} \algfn{GuidedSweep}$(D_A, L_A, \tilde{p}, \tilde{s}_A, \{P_{t,b}\}, K, \Delta)$\\[-2pt]
\rule{\linewidth}{0.4pt}\vspace{1pt}
\begin{enumerate}\setlength{\itemsep}{0.65pt}\setlength{\parsep}{0pt}\setlength{\leftmargin}{1.35em}
\item $M_0 \leftarrow \{(r{=}\emptyset,\, \ell{=}0) \mapsto 1\}$ \algcm{prefix probability mass}
\item \algkw{for} $t = 1, \dots, n_A$ \algkw{do}
\item \quad $M_t \leftarrow \emptyset$
\item \quad \algkw{for each} $(r,\ell)\mapsto M \in M_{t-1}$ \algkw{and} $e_t \in \{0,1\}$ \algkw{do}
\item \quad\quad set newly opened checks to $\tilde{s}_a$; flip checks in col.\ $t$ if $e_t{=}1$
\item \quad\quad \algkw{if} any check closing at $t$ has residual $\ne 0$ \algkw{then continue}
\item \quad\quad drop closed checks $\to r'$ on $O_t$; $\ell' \leftarrow \ell \oplus e_t L_{A,t}$
\item \quad\quad \algkw{if} $\exists\,b\in\mathcal{B}$ with $P_{t,b}(u_b(r')){=}0$ \algkw{then continue}
\item \quad\quad $w \leftarrow \tilde{p}_t$ \algkw{if} $e_t{=}1$ \algkw{else} $1{-}\tilde{p}_t$ \algcm{prior weight, never $q_{t,b}$}
\item \quad\quad $M_t[r',\ell'] \leftarrow M_t[r',\ell'] + M \cdot w$ \algcm{sum equivalent prefixes}
\item \quad \algkw{for each} $(r,\ell)\in M_t$ \algkw{do}
\item \quad\quad $\sigma_t(r,\ell) \leftarrow \log M_t[r,\ell] + \sum_{b\in\mathcal{B}} \log P_{t,b}(u_b(r))$
\item \quad prune $\sigma_t < \max\sigma_t - \Delta$; retain top $K$ states by $\sigma_t$
\item \algkw{return} $\{\ell \mapsto M_{n_A}[\emptyset,\ell]\}$
\end{enumerate}
\vspace{1pt}\rule{\linewidth}{0.8pt}
\end{minipage}
\end{figure*}

In Algorithm~\ref{alg:lookahead}, $N(j)$ is the set of checks incident to fault $j$, $\tilde{L}_{0,j}=\log\frac{1-\tilde{p}_j}{\tilde{p}_j}$ is its prior log-likelihood ratio, and $m_{a\to j}=\log\frac{\Pr(e_j=0)}{\Pr(e_j=1)}$ is the check-to-variable message from check $a$ to fault $j$ (columns are indexed $1,\dots,n_A$ in sweep order; steps~1--4 run once per shot and are reused for both sweep directions). In Algorithm~\ref{alg:sweep}, $L_{A,t}\in\F^k$ is column $t$ of $L_A$, missing entries of $M_t$ default to $0$, and for each block $b\in\mathcal{B}$ the target suffix parity vector $u_b(r)\in\F^{|b|}$ equals $r_a$ if check $a\in b$ is open, $\tilde{s}_a$ if $a$ has not yet opened, and $0$ if $a$ has already closed.

\textit{Cross-sector Bayes update.}---Starting from the fixed circuit DEM, each independent fault mechanism $i$ (with probability $p_i$) triggers detectors in sector $A$, sector $B$, or both (for Pauli-$Y$ errors). When projected onto sector $B$ to form $D_B$, multiple full-DEM mechanisms can share the same detector pattern and therefore collapse into the same column $r$ of $D_B$, whose binary parity $e_r$ is the XOR of those mechanisms. Writing $p_r$ for the prior odd-parity probability of column $r$ and $p_{r \setminus i}$ for the odd-parity probability of the remaining mechanisms on $r$ excluding $i$, Bayes' rule gives the conditional probabilities that mechanism $i$ fired given $e_r = 1$ or $e_r = 0$:
\begin{equation}\label{eq:bayes}
a_{i1} = \frac{p_i(1-p_{r\setminus i})}{p_r},\qquad
a_{i0} = \frac{p_i\,p_{r\setminus i}}{1-p_r}.
\end{equation}
Given helper marginal $q_r$, setting $u_i = q_r a_{i1} + (1-q_r) a_{i0}$ yields the factorized target prior $p'_j = \frac{1}{2}[1 - \prod_{i \mapsto j}(1-2u_i)]$. Flipping any fault with $p'_j > \frac{1}{2}$ shifts $s_A$ and the logical class accordingly while leaving all coset probabilities $Z_\ell$ unchanged.

\textit{Box clipping and bidirectional lower-bound merge.}---For any single open check $a$, let $S_{t,a}$ be the set of remaining columns $j > t$ incident to $a$; under independent flips $q_j$, the probability that those columns give odd parity on $a$ is $\frac{1}{2}[1 - \prod_{j \in S_{t,a}}(1-2q_j)]$. Clipping $q_{j,b} \in [\tilde{p}_j, 1-\tilde{p}_j]$ enforces $|1-2q_{j,b}| \le 1-2\tilde{p}_j$, ensuring that tiny BP marginals never push a single check's odd-parity estimate below its $\tilde{p}$-prior while still allowing $q_{j,b} > \frac{1}{2}$ to reward likely faults. Separately, because Algorithm~\ref{alg:sweep} updates $M_t$ strictly with $(\tilde{p}_t, 1-\tilde{p}_t)$ and sums distinct valid prefixes, each sweep sums the exact $\tilde{p}$-probabilities over a subset of equivalent errors in logical class $\ell$, so taking $\hat{Z}_\ell = \max(\hat{Z}_\ell^{\mathrm{fwd}}, \hat{Z}_\ell^{\mathrm{rev}})$ gives a valid lower bound on the true coset probability $Z_\ell(\tilde{s}_A;\tilde{p})$.

\section{Evaluation Protocol and External Baselines}\label{sec:proto}

\begin{figure*}[tp]
\centering
\includegraphics[width=\textwidth]{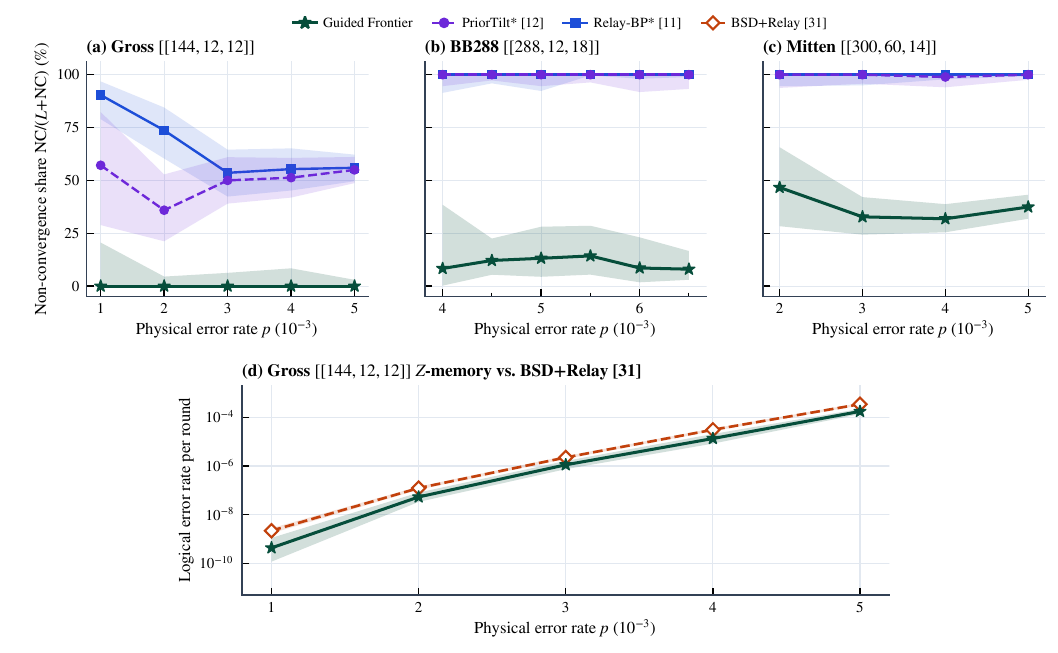}
\caption{\label{fig:s1_anatomy}Non-convergence anatomy and Gross $Z$-memory comparison against published BSD+Relay~\cite{bsd} (shaded bands show $95\%$ confidence intervals). Asterisks (\texttt{PriorTilt*}, \texttt{Relay-BP*}) mark baselines enhanced with the same Stage-1 gate and $X/Z$ correlation updates as Guided \Frontier{}. \textbf{(a--c)}~Non-convergence share $\mathrm{NC}/(L+\mathrm{NC})$ across equal-$X/Z$ sweeps on 12-round Gross $[[144,12,12]]$, 18-round BB288 $[[288,12,18]]$, and 14-round Mitten $[[300,60,14]]$. \textbf{(d)}~Per-round logical error rate on 12-round Gross $[[144,12,12]]$ $Z$-memory versus Ref.~\cite{bsd}'s directly released BSD+Relay counts.}
\end{figure*}

\textit{Logical error rate accounting.}---On an $R$-round memory experiment prepared and measured in basis $A$ ($R=d$ on Gross, BB288, and Mitten), out of $N$ total shots any syndrome-valid correction with at least one wrong logical observable counts as a logical failure ($L$), and any syndrome-invalid output or empty search counts as a non-convergence ($\mathrm{NC}$). The $R$-round block failure probability is $P = (L+\mathrm{NC})/N$, and primary sweeps average equal $X$- and $Z$-basis shot counts. Throughout both the main text and Figs.~\ref{fig:s1_anatomy}--\ref{fig:s6_stock}, we report the per-round block logical error rate $1-(1-P)^{1/R}$ without dividing by $k$ (raw integer counts $L, \mathrm{NC}, N$ are archived in \href{https://gitlab.inria.fr/leverrie/guided-frontier-repro}{\texttt{guided-frontier-repro}}). Error bars and shaded bands denote $95\%$ confidence intervals (exact binomial intervals for error rates, with one-sided $95\%$ upper bounds at zero observed failures, and normal/Student-$t$ $95\%$ intervals for mean decode times).

\textit{External baselines.}---For a fair comparison, our matched-input benchmarks evaluate external baselines behind the identical Stage-1 BP gate and two-way $X/Z$ conditioning as Guided \Frontier{} (marked with an asterisk, e.g., \texttt{PriorTilt*}, \texttt{Relay-BP*}, and \texttt{BP+OSD-CS10*}, in \MainFigPerf{} and Figs.~\ref{fig:s1_anatomy}--\ref{fig:s6_stock}):
\begin{itemize}\setlength{\itemsep}{0.3pt}\setlength{\parsep}{0pt}\setlength{\topsep}{2pt}\setlength{\leftmargin}{1.2em}
\item \textbf{PriorTilt}~\cite{priortilt} and \textbf{Relay-BP}~\cite{relay}: reference implementations run with generous retry budgets behind the shared Stage-1 gate and two-way conditioning (PriorTilt uses its published three-phase BB144 schedule with $3{,}000$ rounds in \MainFigPerf{}, plus BB288-tuned $3{,}000$--$12{,}000$-round schedules in Fig.~\ref{fig:s2_ext}e--f; unconditioned single-sector runs appear in Fig.~\ref{fig:s6_stock}).
\item \textbf{BP-guided beam search}~\cite{bpbeam} and \textbf{BP-informed Tesseract}~\cite{tesseract,bptesseract}: evaluated on 12-round Gross $[[144,12,12]]$ $Z$-memory under both single-sector and matched two-way inputs (\texttt{BeamSearch32}, \texttt{BeamSearch64}, plain Tesseract, and BP-informed Tesseract at $\alpha=0$ and $\alpha=0.5$, using a local C++ Tesseract implementation with priority-queue cap $5{,}000$).
\item \textbf{Telescoping CPU S3}~\cite{mitten}: the CPU-only multi-stage cascade of Ref.~\cite{mitten}, built on GARI graph rewiring~\cite{gari} (stages S3-A/B and S3-A/B/C, with GPU and commercial ILP stages disabled), evaluated on 14-round Mitten $[[300,60,14]]$ using the released settings from Ref.~\cite{mitten}'s $150$-qubit Mitten benchmark both standalone and behind the shared Stage-1 gate, counting every non-convergent shot as $\mathrm{NC}$.
\item \textbf{Published BSD+Relay}~\cite{bsd} and \textbf{blind CPM transfer}~\cite{okada2026}: Ref.~\cite{bsd}'s directly released $Z$-memory counts on matching 12-round Gross circuits (converted at $R=12$) and on Ref.~\cite{bsd}'s released BB288 circuit ($p=6\times 10^{-3}$), together with an independently sourced transfer test on verbatim 10-round pair-partition CPM $[[196,28,10]]$ circuits comparing unmodified Guided \Frontier{} against \texttt{PriorTilt*}, \texttt{Relay-BP*}, and \texttt{BP+OSD-CS10*}~\cite{panteleev,roffe}.
\end{itemize}

\textit{Hardware, circuit noise definitions, and reproducibility archive.}---Throughout, $[[n,k,d]]$ denotes the static stabilizer code distance $d$ (Ref.~\cite{cheng2026cert} certifies circuit-level distances $10$ and $16$ for the standard Gross and BB288 schedules, respectively). Table~\ref{tab:s1_circuits} summarizes how the physical error parameter $p$ enters each primary circuit family and identifies the upstream circuit sources (all bundled in \href{https://gitlab.inria.fr/leverrie/guided-frontier-repro}{\texttt{guided-frontier-repro}}). Single-core timings were measured on an idle Apple M4 Pro using a single thread (warmup excluded, identical shots across decoders, and continuous load monitoring to reject noisy runs); all primary latency figures and percentile tables draw from one unified $8{,}100$-frame timing suite across all $15$ primary code and noise points. Large-sample accuracy runs used an Intel Xeon cluster with independent deterministic seeds. Exact solver configurations, software and circuit checksums, full CSV tables, raw aggregate JSON files, and figure-reproduction scripts are archived at \href{https://gitlab.inria.fr/leverrie/guided-frontier-repro}{\nolinkurl{gitlab.inria.fr/leverrie/guided-frontier-repro}} alongside the decoder package at \href{https://gitlab.inria.fr/leverrie/guided-frontier}{\nolinkurl{gitlab.inria.fr/leverrie/guided-frontier}}.

\begin{table*}[tbp]
\centering
\caption{\label{tab:s1_circuits}Circuit-level noise definitions (parameterized by $p$) and upstream sources for the three primary memory benchmarks (each evaluated over $R=d$ syndrome rounds with equal $X$- and $Z$-basis shot counts). Here $\mathcal{D}_1(p)$ and $\mathcal{D}_2(p)$ denote single- and two-qubit depolarizing channels of total error probability $p$ (so $\mathcal{D}_1(p)$ before a noiseless readout flips the measured basis with probability $2p/3$).}
\begin{ruledtabular}
\begin{tabular}{lllllll}
Code ($R$) & Source & 2Q gate & Reset & Idle & Ancilla readout & Final data readout (flip prob.) \\
\hline
Gross $[[144,12,12]]$ ($12$) & Bravyi / BSD~\cite{bravyi,bsd} & $\mathcal{D}_2(p)$ & $\mathcal{D}_1(p)$ & $\mathcal{D}_1(p)$ & flip $p$ & flip $p$ ($p$) \\
BB288 $[[288,12,18]]$ ($18$) & Relay-BP~\cite{relay}\footnotemark[1] & $\mathcal{D}_2(p)$ & $X$/$Z$ flip $p$ & $\mathcal{D}_1(p)$ & flip $p$ & noiseless ($0$) \\
Mitten $[[300,60,14]]$ ($14$) & \texttt{a7b/yarn}~\cite{mitten} & $\mathcal{D}_2(p)$ & anc.\ $\mathcal{D}_1(p)$\footnotemark[2] & none & $\mathcal{D}_1(p)$ ($2p/3$) & $\mathcal{D}_1(p)$ ($2p/3$) \\
\end{tabular}
\end{ruledtabular}
\footnotetext[1]{Matches the $198$-tick \texttt{trmue/relay} circuits verbatim at $p\in\{4,5,6\}\times 10^{-3}$ (noise-rescaled at $\{4.5,5.5,6.5\}\times 10^{-3}$); Ref.~\cite{bsd}'s separate $145$-tick $Z$-memory BB288 circuit ($p=6\times 10^{-3}$) is used only for the supplemental BSD+Relay comparison.}
\footnotetext[2]{Initial data-qubit reset is noiseless; ancilla resets apply $\mathcal{D}_1(p)$.}
\end{table*}

\section{Failure Anatomy, Tail Scaling, and External Comparators}\label{sec:primary}

\begin{figure*}[tp]
\centering
\includegraphics[width=\textwidth]{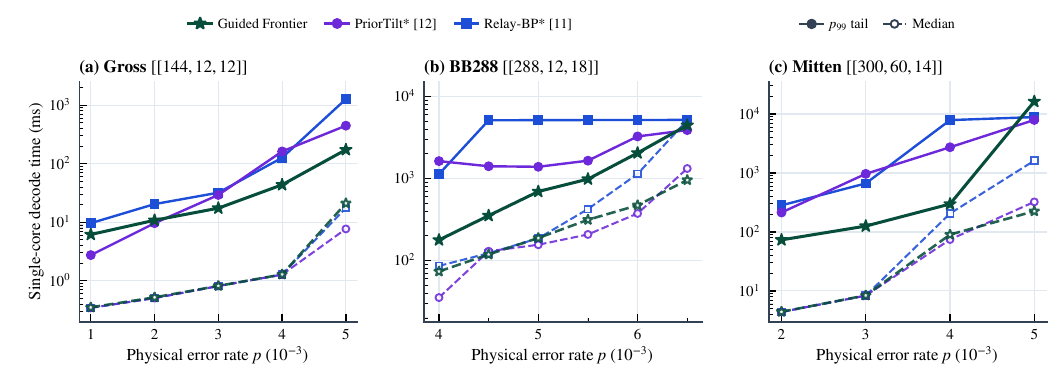}
\caption{\label{fig:s1_tails}Idle single-core Apple M4 Pro tail-latency scaling on common equal-$X/Z$ shots, complementing the mean runtimes in \MainFigPerf{}(d--f). Solid filled curves show $99$th-percentile ($p_{99}$) latency and dashed open curves show medians across 12-round Gross $[[144,12,12]]$, 18-round BB288 $[[288,12,18]]$, and 14-round Mitten $[[300,60,14]]$. Here \texttt{PriorTilt*}~\cite{priortilt} and \texttt{Relay-BP*}~\cite{relay} are enhanced versions sharing the same Stage-1 BP gate and two-way $X/Z$ correlation updates as Guided \Frontier{}.}
\end{figure*}

\begin{figure*}[p]
\centering
\includegraphics[width=\textwidth]{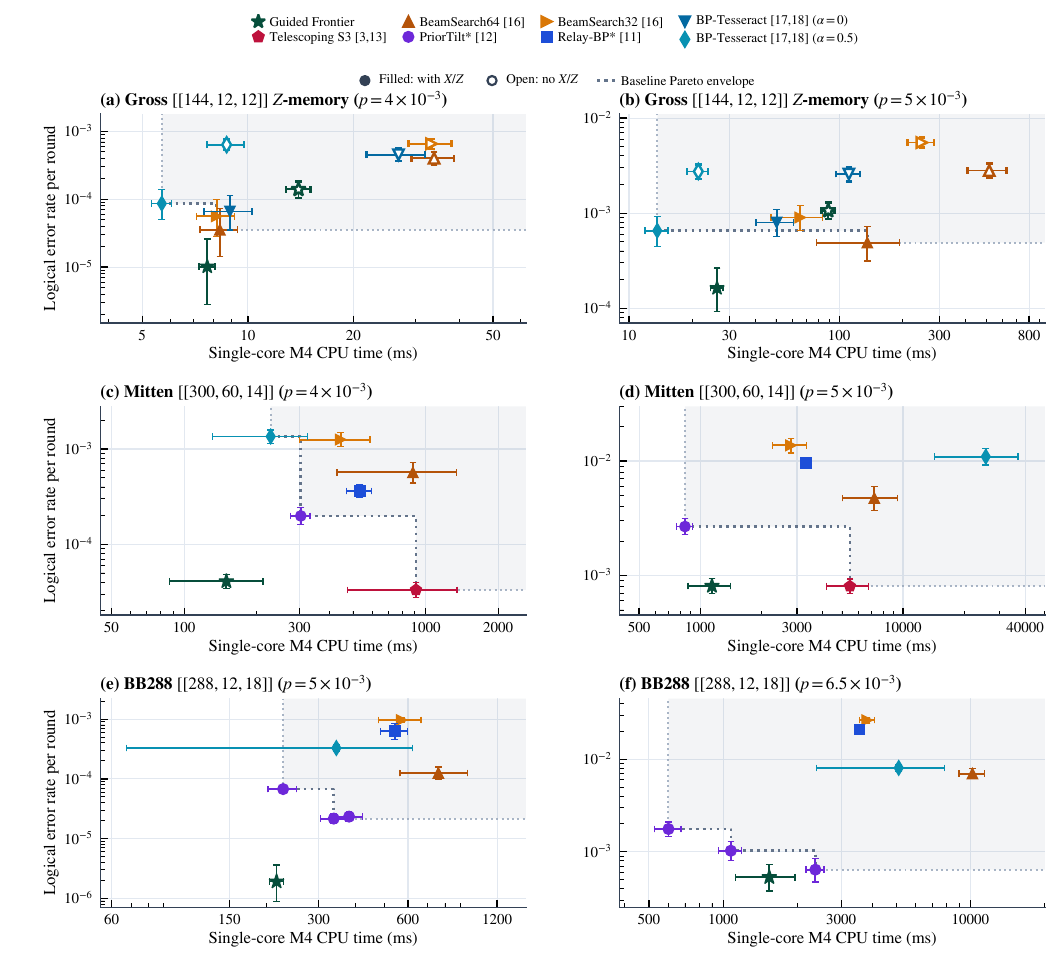}
\caption{\label{fig:s2_ext}Speed--accuracy Pareto comparisons against external single-core CPU decoders (per-round logical error rate with $95\%$ confidence vertical bars versus idle Apple M4 Pro mean CPU time with $\pm 1$ standard error horizontal bars; no GPU batching). Filled markers include $X/Z$ correlations (via our shared Stage-1 gate and two-way conditioning, marked with asterisks for \texttt{PriorTilt*} and \texttt{Relay-BP*}, or natively for Telescoping S3); open markers decode a single sector; dotted staircase and shading mark the discrete baseline Pareto boundary and dominated region. \textbf{(a,b)}~Gross $Z$-memory versus \texttt{BeamSearch32}/\texttt{BeamSearch64}~\cite{bpbeam} and BP-informed Tesseract~\cite{tesseract,bptesseract} (local C++ implementation, queue cap $5{,}000$; plain Tesseract~\cite{tesseract} counts are in \href{https://gitlab.inria.fr/leverrie/guided-frontier-repro}{\texttt{guided-frontier-repro}}). \textbf{(c,d)}~Mitten versus CPU-only Telescoping S3~\cite{mitten} (using GARI~\cite{gari}), \texttt{PriorTilt*}~\cite{priortilt}, \texttt{Relay-BP*}~\cite{relay}, beam search, and BP-informed Tesseract ($\alpha=0.5$). \textbf{(e,f)}~BB288 versus \texttt{Relay-BP*}, beam search, BP-informed Tesseract ($\alpha=0.5$), and three BB288-tuned \texttt{PriorTilt*} schedules ($3{,}000$--$12{,}000$ rounds, rightmost point: prespecified primary).}
\end{figure*}

\textit{Failure modes and external $Z$-memory (Fig.~\ref{fig:s1_anatomy}).}---Figures~\ref{fig:s1_anatomy}(a--c) expose the mechanism behind Guided \Frontier{}'s widening advantage on larger and higher-weight codes. Two-way \texttt{PriorTilt*} and \texttt{Relay-BP*} fail primarily by non-convergence on Gross and almost exclusively by non-convergence on BB288 and Mitten, even under generous retry budgets. Guided \Frontier{} records zero non-convergences on Gross or GB $[[102,22,9]]$ and keeps non-convergences near one in ten failures on BB288. On Mitten, roughly one-third to one-half of default failures are non-convergences under the fixed search budget ($K=8{,}192$), leaving headroom when more memory and compute are available. Against Ref.~\cite{bsd}'s published BSD+Relay $Z$-memory counts (Fig.~\ref{fig:s1_anatomy}d), Guided \Frontier{} achieves consistently lower logical error rates at every tested Gross noise rate and on Ref.~\cite{bsd}'s released BB288 circuit. The large gap against matched-input \texttt{PriorTilt*} and \texttt{Relay-BP*} confirms that guided dynamic programming drives the advantage.

\textit{Tail-latency scaling and runtime caveats (Fig.~\ref{fig:s1_tails}).}---Figure~\ref{fig:s1_tails} tracks median and $99$th-percentile ($p_{99}$) single-core runtimes alongside the means in \MainFigPerf{}(d--f). Guided \Frontier{} maintains a lower mean runtime than \texttt{Relay-BP*} across all $15$ tested points, and lower $p_{99}$ latency than both baselines across the intermediate-noise regime (Gross $p\ge 3\times 10^{-3}$, BB288 $p\le 6\times 10^{-3}$, and Mitten $p\le 4\times 10^{-3}$). Two timing caveats deserve mention. First, because Relay-BP's Python interface does not expose an in-place prior update, each two-way conditioned shot constructs a fresh decoder instance; direct profiling shows this construction cost contributes noticeably on Gross (where runtimes are shortest) but only a few percent on BB288 and Mitten. Second, rare widened retries on hard shots at the highest tested noise rates produce multi-second outliers that lift Guided \Frontier{}'s mean and $p_{99}$ slightly above \texttt{PriorTilt*} on BB288 ($p=6.5\times 10^{-3}$) and its $p_{99}$ above both baselines on Mitten ($p=5\times 10^{-3}$, where its mean remains lower), even though its median decode time stays lower than both at those points; these rare outliers also introduce noticeable finite-sample variance across small timing banks.

\textit{External CPU comparators and BB288-tuned PriorTilt (Fig.~\ref{fig:s2_ext}).}---Figure~\ref{fig:s2_ext} evaluates speed--accuracy trade-offs against additional CPU decoders. On Gross $Z$-memory (Fig.~\ref{fig:s2_ext}a--b), Guided \Frontier{} occupies the lower-left Pareto corner: it beats plain Tesseract~\cite{tesseract} (in the archived data), BP-informed Tesseract~\cite{tesseract,bptesseract} with its exact lower-bound search heuristic ($\alpha=0$; local C++ implementation with priority-queue cap $5{,}000$), and BP-guided beam search (\texttt{BeamSearch32}/\texttt{BeamSearch64}) in accuracy while matching or beating them in single-core CPU time. Weighting Tesseract's search heuristic with BP beliefs ($\alpha=0.5$) speeds it up on Gross by pruning more aggressively, at the cost of substantially higher error rates. On 14-round Mitten (Fig.~\ref{fig:s2_ext}c--d), Guided \Frontier{} clearly outperforms the two-stage CPU Telescoping solver (S3-A/B) and runs much faster on a single CPU core than full three-stage Telescoping (S3-A/B/C~\cite{mitten}, built on GARI graph rewiring~\cite{gari} and evaluated with Ref.~\cite{mitten}'s released $150$-qubit settings). In accuracy, Guided \Frontier{} matches S3-A/B/C closely at $p=5\times 10^{-3}$, whereas S3-A/B/C reaches a slightly lower error rate at $p=4\times 10^{-3}$ at much higher computational cost. Finally, to test whether our BB288 advantage in \MainFigPerf{} stems from PriorTilt's published BB144 schedule, Fig.~\ref{fig:s2_ext}(e--f) reports paired holdouts against three BB288-tuned \texttt{PriorTilt*} schedules ($3{,}000$--$12{,}000$ rounds, selected on a separate development bank). At $p=5\times 10^{-3}$, Guided \Frontier{} lowers the logical error rate by more than an order of magnitude below all three tuned schedules while running faster than both $6{,}000$-round finalists; at $p=6.5\times 10^{-3}$, it runs faster than the $12{,}000$-round primary schedule at comparable accuracy (overlapping confidence intervals) while clearly outperforming the faster $3{,}000$- and $6{,}000$-round schedules.

\clearpage
\onecolumngrid
\noindent\begin{minipage}{\textwidth}
\centering
\includegraphics[width=\textwidth]{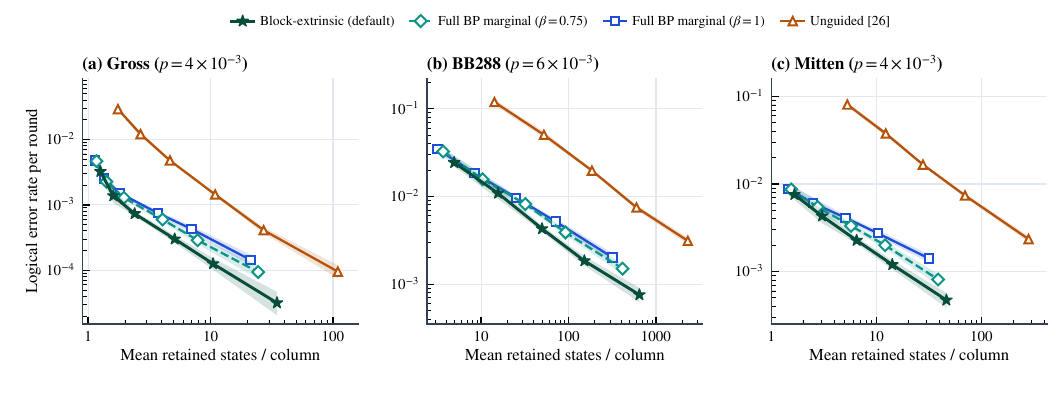}
\makeatletter\def\@captype{figure}\makeatother
\caption{\label{fig:s3_ablation}Effect of excluding intra-block messages from the BP lookahead across single-sweep frontier widths (sweeping $\Delta$ with identical $X/Z$-conditioned priors and check blocks $|b|\le 4$; per-round logical error rate with $95\%$ confidence bands) on 12-round Gross $[[144,12,12]]$ ($p=4\times 10^{-3}$), 18-round BB288 $[[288,12,18]]$ ($p=6\times 10^{-3}$), and 14-round Mitten $[[300,60,14]]$ ($p=4\times 10^{-3}$). Excluding intra-block messages consistently lowers single-sweep logical error rates at matched retained frontier width relative to full BP marginals and the unguided static lookahead of Ref.~\cite{frontier}.}
\end{minipage}
\vspace{4pt}
\twocolumngrid

\section{Ablations, Generality, Blind Transfer, and Operating Boundaries}\label{sec:controls}

\textit{Block-message exclusion and box clipping (Fig.~\ref{fig:s3_ablation}).}---\MainFigGuide{} separates the roles of BP guidance (compressing search work at equal accuracy) and cross-sector conditioning (lowering the reachable error floor). Figure~\ref{fig:s3_ablation} isolates why computing each block's lookahead from \emph{extrinsic} messages matters: feeding full BP marginals into a block double-counts checks already inside that block, whereas excluding intra-block messages consistently lowers single-sweep error rates at matched retained frontier width across Gross, BB288, and Mitten (retaining only tens of states per column on Gross and Mitten and a few hundred on BB288 at our default pruning window). In a companion multi-code control, removing the clipping box $q_{j,b}\in[\tilde{p}_j, 1-\tilde{p}_j]$ lowered single-sweep errors only marginally while roughly doubling tail search work and width-cap truncations; clipping therefore protects runtime tails at negligible accuracy cost.

\textit{Additional codes and noise models (Fig.~\ref{fig:s4_controls}).}---Without changing parameters, Guided \Frontier{} transfers across six additional paired matched-input settings beyond \MainFigPerf{}---generalized-bicycle GB102 $[[102,22,9]]$ at $p\in\{3,4\}\times 10^{-3}$, Gross $[[144,12,12]]$ under SI1000 and $Y$-biased noise, hypergraph-product HGP $[[225,9,6]]$, and quasi-cyclic lifted-product LP $[[169,17]]$ (Fig.~\ref{fig:s4_controls}). Across all six paired benchmarks, Guided \Frontier{} achieves lower observed logical error rates than both \texttt{PriorTilt*} and \texttt{Relay-BP*} (with overlapping confidence intervals at the lowest-count settings, Gross SI1000 and GB102 at $p=3\times 10^{-3}$). Across ten additional single-arm settings spanning five codes---BB70, BB72, BB90, Gross under SI1000 and $Z$-biased noise ($\eta\in\{10,100\}$), and 18-round 108-logical Mitten $[[540,108,18]]$---the unmodified decoder records zero non-convergences throughout (full counts and Stage-1 exit/false-positive rates are archived in \href{https://gitlab.inria.fr/leverrie/guided-frontier-repro}{\texttt{guided-frontier-repro}}).

\onecolumngrid
\clearpage
\noindent\begin{minipage}{\textwidth}
\centering
\includegraphics[width=\textwidth]{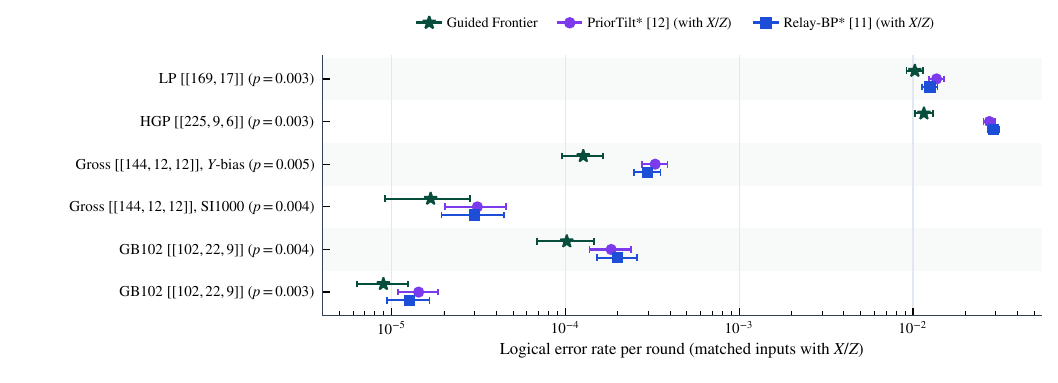}
\makeatletter\def\@captype{figure}\makeatother
\caption{\label{fig:s4_controls}Additional paired CSS benchmarks beyond \MainFigPerf{} (per-round logical error rate with $95\%$ confidence intervals; \texttt{PriorTilt*}~\cite{priortilt} and \texttt{Relay-BP*}~\cite{relay} share the identical Stage-1 BP gate and two-way $X/Z$ conditioning as Guided \Frontier{}). Benchmarks cover 9-round generalized-bicycle GB102 $[[102,22,9]]$ ($p\in\{3,4\}\times 10^{-3}$), 12-round Gross $[[144,12,12]]$ under SI1000 (superconducting-inspired noise with $2p$ reset and $5p$ measurement error) and $Y$-bias ($90\%$ $Y$-biased Pauli noise, $\eta_Y=9$), 6-round hypergraph-product HGP $[[225,9,6]]$, and 8-round quasi-cyclic lifted-product LP $[[169,17]]$ (uniform depolarizing noise where not labeled).}
\end{minipage}
\vspace{12pt}

\noindent\begin{minipage}{\textwidth}
\centering
\includegraphics[width=\textwidth]{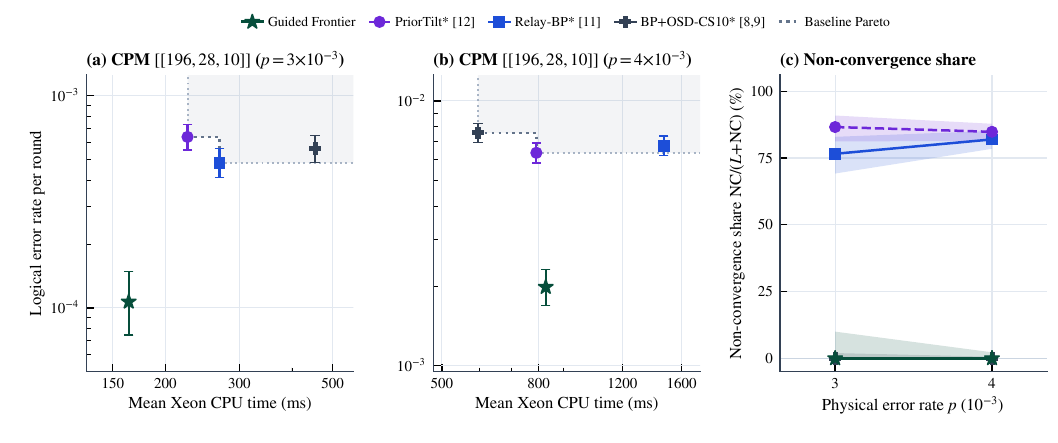}
\makeatletter\def\@captype{figure}\makeatother
\caption{\label{fig:s5_cpm}Blind external transfer on verbatim 10-round pair-partition CPM $[[196,28,10]]$ circuits~\cite{okada2026} (certified circuit distance $10$, common equal-$X/Z$ shots, $95\%$ confidence bars and bands). Asterisks (\texttt{PriorTilt*}, \texttt{Relay-BP*}, \texttt{BP+OSD-CS10*}) mark baselines enhanced with the identical Stage-1 gate and two-way $X/Z$ conditioning. \textbf{(a,b)}~Per-round logical error rate versus single-core Xeon mean CPU time at $p=3\times 10^{-3}$ and $p=4\times 10^{-3}$ comparing unmodified Guided \Frontier{} against \texttt{PriorTilt*}~\cite{priortilt}, \texttt{Relay-BP*}~\cite{relay}, and \texttt{BP+OSD-CS10*}~\cite{panteleev,roffe} (dotted staircase and light shading mark the discrete baseline Pareto boundary and dominated region). \textbf{(c)}~Non-convergence share $\mathrm{NC}/(L+\mathrm{NC})$ across both noise rates (Guided \Frontier{} and \texttt{BP+OSD-CS10*} both record $0\%$).}
\end{minipage}
\vspace{6pt}
\twocolumngrid

\textit{Blind external third-family transfer (Fig.~\ref{fig:s5_cpm}).}---As an independently sourced transfer test outside the code families used during development, Fig.~\ref{fig:s5_cpm} evaluates the unmodified decoder on verbatim 10-round pair-partition CPM $[[196,28,10]]$ circuits~\cite{okada2026} (certified circuit distance $10$) against \texttt{PriorTilt*}, \texttt{Relay-BP*}, and \texttt{BP+OSD-CS10*} behind the identical Stage-1 gate. At both tested noise rates, Guided \Frontier{} achieves substantially lower logical error rates than all three baselines with zero non-convergences and zero wrong Stage-1 exits, whereas \texttt{PriorTilt*} and \texttt{Relay-BP*} again fail predominantly by non-convergence (Fig.~\ref{fig:s5_cpm}c). In single-core Xeon CPU time, Guided \Frontier{} runs faster than all three baselines at $p=3\times 10^{-3}$ and remains faster than \texttt{Relay-BP*} at $p=4\times 10^{-3}$, where \texttt{PriorTilt*} and \texttt{BP+OSD-CS10*} run slightly faster at significantly higher error rates.

\onecolumngrid
\vspace{6pt}
\noindent\begin{minipage}{\textwidth}
\centering
\includegraphics[width=\textwidth]{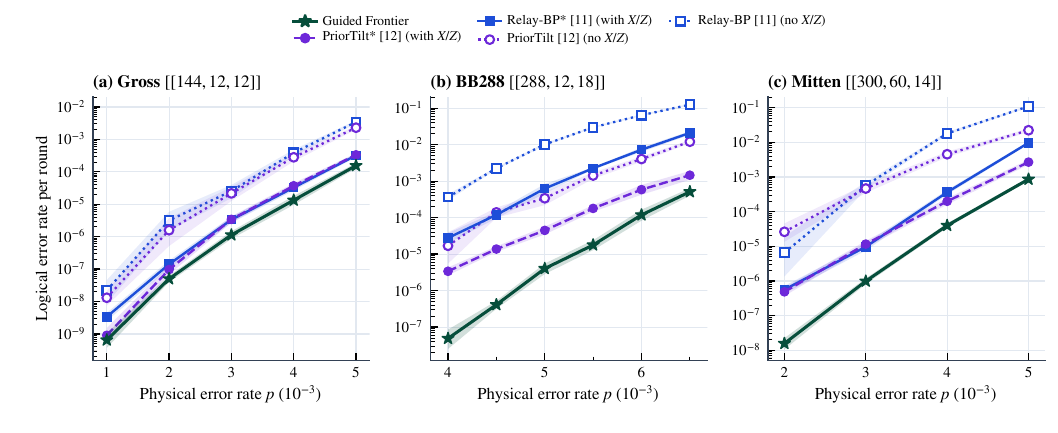}
\makeatletter\def\@captype{figure}\makeatother
\caption{\label{fig:s6_stock}Effect of cross-sector $X/Z$ conditioning on iterative baselines across \textbf{(a)}~12-round Gross $[[144,12,12]]$, \textbf{(b)}~18-round BB288 $[[288,12,18]]$, and \textbf{(c)}~14-round Mitten $[[300,60,14]]$ (per-round logical error rate with $95\%$ confidence bands). Dotted open curves show standard single-sector PriorTilt~\cite{priortilt} and Relay-BP~\cite{relay} run directly on the unconditioned target-sector DEM without Stage-1 gating or $X/Z$ updates; filled curves (\texttt{PriorTilt*}, \texttt{Relay-BP*}) show the enhanced versions sharing our Stage-1 BP gate and two-way $X/Z$ conditioning from \MainFigPerf{}, alongside Guided \Frontier{}.}
\end{minipage}
\vspace{6pt}
\twocolumngrid

\textit{Impact of cross-sector conditioning on iterative baselines (Fig.~\ref{fig:s6_stock}).}---In \MainFigPerf{}, \texttt{PriorTilt*} and \texttt{Relay-BP*} are evaluated behind the same Stage-1 BP gate and two-way $X/Z$ conditioning as Guided \Frontier{}. Figure~\ref{fig:s6_stock} places those enhanced baselines alongside standard single-sector decoding---running PriorTilt and Relay-BP directly on the unconditioned target-sector DEM without Stage-1 gating or $X/Z$ updates---across Gross $[[144,12,12]]$, BB288 $[[288,12,18]]$, and Mitten $[[300,60,14]]$. Two-way $X/Z$ conditioning alone cuts the per-round logical error rate of standard single-sector PriorTilt and Relay-BP by roughly an order of magnitude across most of the sweep. Relative to standard single-sector PriorTilt and Relay-BP, Guided \Frontier{} reduces the per-round logical error rate by one to more than three orders of magnitude across the three codes.

\textit{Negative results and operating boundaries.}---Three controls scope where the approach helps and where it reaches its limits:
\begin{enumerate}\setlength{\itemsep}{0.4pt}\setlength{\parsep}{0pt}\setlength{\leftmargin}{1.3em}\setlength{\topsep}{2pt}
\item \emph{Disordered-memory BP degrades guidance.} Replacing damped SP with a single-convergence disordered-memory BP guide significantly increased single-sweep failures across a multi-code screen, because locking onto a single BP solution frequently steered the dynamic program into the wrong logical coset.
\item \emph{Stage-1 screening behavior.} Across the high-distance primary sweeps, wrong fast-path exits were absent on BB288 and Mitten and rare on Gross (where replaying those shots without Stage~1 still produced the same logical error in most cases). On small distance-6 codes such as BB $[[72,12,6]]$, Stage-1 false positives occur more visibly (counts archived in \href{https://gitlab.inria.fr/leverrie/guided-frontier-repro}{\texttt{guided-frontier-repro}}), yet disabling Stage~1 leaves overall accuracy statistically unchanged while slowing decoding severalfold.
\item {\interlinepenalty=10000 \emph{Guide-agnostic headroom on non-convergences.} Using PriorTilt posteriors to build the block lookahead strictly on shots where the default pass fails to converge cuts residual failures substantially on high-noise BB288 and Mitten without slowing sub-threshold decoding. Pure SP remains the default for simplicity.\par}
\end{enumerate}

\end{document}